\documentclass[a4paper]{aa}  
\usepackage[utf8]{inputenc}
\usepackage{xspace,amsmath,amsfonts,amssymb}
\usepackage{graphicx}
\usepackage{txfonts}
\usepackage{bm}
\usepackage{bbm} 
\usepackage{siunitx, verbatim}
\usepackage[colorlinks=true, allcolors=blue,backref]{hyperref}
\usepackage{multirow}
\usepackage[dvipsnames]{xcolor}
\definecolor{mydarkblue}{rgb}{0., 0., 0.35}
\usepackage{xparse}
\usepackage[normalem]{ulem}
\usepackage{soul}

\newcommand{\mofull}{\bm{m}_f} 
\newcommand{\Rofull}{\bm{R}_f} 
\newcommand{\ofull}{\bm{o}_f} 
\newcommand{\mosmall}{\bm{m}_s}
\newcommand{\Rosmall}{\bm{R}_s} 
\newcommand{\osmall}{\bm{o}_s}

\newcommand{\gui}[1]{``#1''\xspace}
\graphicspath{{./figures}{./}}

\begin{document} 
%\date{Preprint compiled \today, to be published}%% pour HAL/arXiv
\date{Preprint of \url{https://doi.org/10.1051/0004-6361/202557849}}

\doi{\url{https://doi.org/10.1051/0004-6361/202557849}}
\idline{A\&A to be published (2026)}

   \title{Myopic deconvolution of adaptive-optics-corrected images }
   \subtitle{Marginal approach with a support constraint}
   \author{A. Yan\inst{1}
           \fnmsep\thanks{AY was with ONERA at the time this research was performed and can currently be reached at alix.yan@inserm.fr.}
          \and
          R. F\'etick\inst{1}  
         \and
          L. M. Mugnier\inst{1}  
         \and
          J.-F. Giovannelli\inst{2}  
         \and
         C. Petit\inst{1}  
          }

   \institute{DOTA, ONERA, Université Paris Saclay, F-92322 Châtillon, France\\
              \email{Firstname.Lastname@onera.fr}
         \and
             IMS (Univ. Bordeaux, CNRS, B-INP), Talence, France \\
             \email{Giova@IMS-Bordeaux.fr}
             }

  \abstract
   {}
   {Observations with a telescope are limited in resolution by the point spread function (PSF), and restoring fine details requires deconvolution. This process is particularly difficult in adaptive-optics (AO)-corrected imaging, as the PSF is often poorly known, in addition to the usual difficulties.}
    {We estimated the PSF directly from images of extended objects observed against a dark background using a marginal approach in which the object is integrated out of the estimation problem. This method focuses on estimating PSF parameters and object and noise hyperparameters based on a marginalized maximum a posteriori framework. To reduce the number of parameters, we adopted a parametric PSF model tailored to AO observations, whose parameters have a clear physical meaning. Finally, to improve the PSF estimation quality, and in turn the image restoration, we used the object support as a strong constraining information. While a support constraint is straightforward to include in joint estimation approaches, it is more complex to enforce in the marginal framework. Thus, we addressed its incorporation in the parametric marginal approach by rewriting the imaging model to explicitly account for the object support.}
    {We demonstrate that incorporating prior knowledge of the object support significantly improves PSF estimation accuracy in the marginal framework. The proposed method, which combines a parametric PSF model with a support constraint, is validated on realistic simulations and shown to be robust to variations in the signal-to-noise ratio and to the misestimation of the support. A careful implementation using linear algebra optimizations ensures a computational efficiency comparable to previous methods without support constraints. Finally, we applied our method to on-sky AO-corrected images of asteroids taken by the SPHERE/ZIMPOL instrument on the European Very Large Telescope, achieving an accurate deconvolution.} 
   {}


\maketitle

\section{Introduction}

Ground-based high-angular-resolution imaging in astronomy is made possible by adaptive optics (AO), which compensates in real-time for aberrations due to atmospheric turbulence \citep{Roddier-l-99}. 
However, the correction is partial \citep{Conan-t-94} and the images are noisy, so AO-corrected images must be deconvolved with care in order to restore the high spatial frequencies of the observed object: deconvolution is an ill-posed inverse problem  \citep{Idier-l-08}.
Because of the random nature of atmospheric turbulence, the residual blur described by the system point spread function (PSF) is generally not completely known. This represents an additional difficulty for the deconvolution, which is termed ``blind'' or ``myopic'' in this case.

There is a large body of work on blind deconvolution, originating in good part from astronomy: \citeauthor{Ayers-88}'s pioneering work used a Gerchberg-Saxton-Papoulis~algorithm
and came up against problems of convergence.
Others used maximum likelihood methods, with an Expectation–maximization algorithm~\citep{Holmes-92} or minimization of an explicit criterion \citep{Lane-92,Jefferies-93,Schulz-a-93,Thiebaut-a-95,Lane-96,Thiebaut-p-02}. 
They have generally recognized the need for regularization other than just positivity (of the object and the PSF) and, in particular, have introduced a legitimate limited bandwidth constraint on the PSF through an ad hoc prior~\citep{Holmes-92,Jefferies-93}. 
For short-exposure images, \cite{Schulz-a-93} introduced a regularization on the PSF through its parameterization by a phase map in the pupil.
For long-exposure images, \cite{Conan-a-98} and \cite{Mugnier-a-04} introduced a physically sound prior on the PSF and cast the problem as a joint maximum a posteriori (MAP) estimation of the object and the PSF, which we denote as the conventional blind deconvolution approach in this paper (see, e.g.,~\citealt{BlancFeraud-l-10} for a review of the blind deconvolution problem). 
However, in the absence of strong constraints on the object and the PSF, the joint estimator has been shown to be degenerate~\citep{Levin-p-09,Blanco-a-11}, i.e., to lead to a wrong (object--PSF) pair even if the noise level tends toward zero or the image size becomes arbitrarily large. 
In the case of a sequence of images, the use of the temporal extra dimension of the data can bring such constraints, whether the object remains the same~\citep{Mugnier-a-01} or evolves continuously~\citep{Soulez-blindvideo-2008}. Yet, in the case considered here, we only have one image of the object of interest. 
Additionally, even with very few unknown PSF parameters and a positivity constraint on the object, this degeneracy often remains in practice, as shown in~\citet{Fetick-a-20}, although some works have been able to cope with it~\citep{The-SPIE-2022,Berdeu-a-24,Berdeu-AO4ELT-25}.

An effective way to overcome these difficulties is to first estimate the PSF alone by “marginalizing” over the object, i.e., by integrating the joint probability density function over all possible objects, 
and then to deconvolve the image with the estimated PSF~\citep{Berger-a-99,Blanc-a-03b,Levin-p-09,Blanco-a-11}.
The so-called parametric marginal approach, which combines
 this marginalization
and the PSF model with very few 
parameters proposed by~\citet{Fetick-a-19b}, has been shown to provide satisfactory restorations of astronomical AO-corrected images~\citep{Fetick-a-20}.

To improve the PSF estimation quality, and in turn the image restoration, adding strong prior information about the observed object would be useful. 
This is particularly necessary for difficult observation conditions, notably in the case of noisy images or poor AO correction performance, such as encountered in low-Earth-orbit satellite imaging~\citep{Petit-p-19}.

For objects observed on a dark background such as astronomical objects and satellites, the object support is one such strong piece of information.
This constraint is particularly suitable when observing Solar System bodies whose images have been recorded (with AO except for 4-Vesta) and restored, for example asteroid 4-Vesta~\citep{Jefferies-93,Fetick-a-19a,Fetick-a-20}, Titan~\citep{Coustenis-a-01}, Ganymede, Io, Neptune, and Uranus~\citep{Mugnier-a-04}, Io~\citep{Marchis-Icarus-02,Marchis-a-05}, asteroids 9-Metis, 18-Melpomene, 19-Fortuna, 216-Kleopatra, and 624-Hektor~\citep{Storrs-a-05}, Io, Titan, and Uranus~\citep{Hom-a-07}, asteroid 2-Pallas~\citep{Carry-a-10}, asteroid 216-Kleopatra~\citep{marchis2021,Berdeu-a-24}, and asteroid 130-Elektra~\citep{hanuvs2017shape,Berdeu-a-24,Berdeu-AO4ELT-25}; additionally, \cite{vernazza2021-large-program} carried out a survey of the largest main-belt asteroids.
Imposing the object support is simple when jointly estimating the PSF and the object but less so in the marginal approach, as the object is integrated out of the problem. The aim of this study was to validate the combination of the marginal approach with an object support constraint, and to demonstrate its effectiveness on realistic simulations and experimental images.

Section~\ref{s-method} presents the imaging model and our method, namely the extension of the marginal method to impose a finite known support for the object. Section~\ref{s-simul} validates our approach by means of simulations, and Sect.~\ref{s-expe} applies our method to an experimental image of asteroid Vesta taken by the European Very Large Telescope (VLT) with the Zurich IMaging POLarimeter (ZIMPOL)  instrument on the Spectro-Polarimetric High-contrast Exoplanet REsearch (SPHERE) system~\citep{Beuzit-a-19}. Section~\ref{s-conclusion} concludes this paper and suggests  avenues for further research.

\section{Imaging model and estimation method}\label{s-method}
\subsection{Imaging model}

We assumed that the image ($\bm{i}$) results from the 2D discrete convolution of the discretized observed object ($\bm{o}$) with the PSF ($\bm{h}$), to which noise ($\bm{n}$; mostly photon noise and detector readout noise) is added, giving the following imaging model~(see, e.g., \citealt{Mugnier-a-04} for more details on the image discretization and the noise model):
\begin{equation}
\bm{i} = \left[\bm{h}\star\bm{o}\right] +\bm{n} , 
\label{eq:im-form}
\end{equation} 
where $\star$ denotes the 2D discrete convolution and $\left[\cdot\right]$ denotes the truncation due to the finite image size.

The noise ($\bm{n}$)  is assumed independent from the object and is approximated as zero-mean, additive, independent (between pixels) and Gaussian, which is a fine description given the flux levels in typical images. Moreover, in the PSF estimation method proposed in this paper, we approximate the noise precision (inverse variance) as homogeneous, and we denote it $\gamma_n$. Therefore, the noise covariance matrix we considered is $\bm{R_n} = 1/\gamma_n \bm{I}$, with $\bm{I}$ the identity matrix.

\subsection{PSF model}
\label{sec:psf-model}

In this study, we simulated and restored astronomical AO-corrected images in a VLT/SPHERE-like context~\citep{Beuzit-a-19} with the ZIMPOL imaging polarimeter, as in~\cite{Fetick-a-20}. We examined long-exposure images and thus long-exposure PSFs, meaning that the exposure time is much longer than the typical evolution time of the atmospheric turbulence. The long-exposure PSF ($\bm{h}$) can be rewritten as the convolution of three PSFs~\citep{Roddier-81}:
\begin{equation}
    \bm{h} = \bm{h}_{\text{stat}}*\bm{h}_{\text{det}}*\bm{h}_{\text{atm}}.
\end{equation}
The first is called the “static” PSF ($\bm{h}_{\text{stat}}$) and depends on the telescope's aperture, central obscuration and spider shapes, and on the static aberrations; the second one $\bm{h}_{\text{det}}$ is the “detector” PSF describing the integration of the image on the detector's pixels, and the last one is the “atmospheric” PSF ($\bm{h}_{\text{atm}}$), which corresponds to the impact of atmospheric turbulence. 
Both static and detector PSFs are supposed to be known (and time invariant) in the following, contrarily to the highly variable atmospheric PSF.  In our work, the static PSF corresponds to a disk with a central occultation corresponding to a disk of smaller diameter, whereas the detector PSF is a one-pixel-width square (its Fourier transform thus being a sinc function).
 The atmospheric PSF ($\bm{h}_{\text{atm}}$) can then be described, in an exact manner for an uncorrected turbulence \citep{Roddier-81} and to a good approximation for an AO-corrected residual turbulence \citep{Conan-t-94}, by the power spectral density (PSD), $W_{\phi}$, of the residual turbulent phase ($\phi$) in the pupil of the telescope:
\begin{equation}
    \bm{h}_{\text{atm}} = 
    \exp(-\sigma^2_{\phi}) \:.\:
    \text{FT}^{-1}( \exp(\text{FT}^{-1}(W_{\phi}))), 
\end{equation}
with  $\sigma^2_{\phi} =  \text{FT}^{-1}(W_{\phi})(0)$ the (total) residual phase variance, so that $\sum\bm{h}_{\text{atm}}=1$.

We used the PSFAO model of~\cite{Fetick-a-19b}, which has been designed specifically for describing a long-exposure AO-corrected PSF with few physical parameters. In this model, the three main parameters of $W_{\phi}$ are:
\begin{itemize}
    \item the Fried parameter ( $r_0$), taken at the imaging wavelength, which describes  the turbulence's strength
    \item the variance ($ v_\phi$) of the corrected spatial frequencies of the residual turbulent phase, which describes the quality of AO correction
    \item the constant ($b$) over the AO correction area to take into account the AO residuals close to the AO cutoff frequency.
\end{itemize}

The model writes as
\begin{equation}
    W_\phi(f) =\left\{
                \begin{array}{ll}
                  0.023\,r_0^{-5/3}f^{-11/3} \,\text{ if }\, f>f_{AO} \\
                  v_\phi\, A \, (1+f^2/\alpha^2)^{-\beta}+b \,\text{ if }\, f\leq f_{AO}.
                \end{array}
              \right.
\end{equation}
One recognizes the Kolmogorov spectrum above the AO cutoff frequency $f_{AO}=N_{act}/(2D)$ and a Moffat function plus a background term below the AO cutoff frequency. In this paper, the power law of the Moffat is fixed to $\beta=1.5$ and the Moffat cutoff is fixed to $\alpha=0.05$ m$^{-1}$ as they are common values for SPHERE/ZIMPOL (see Table 2 in Sect. 4.7 of~\cite{Fetick-t-20}. The factor $A$ is a constant of normalization for the Moffat term so that $v_\phi$ is the phase variance in units of \si{\radian\squared}. This normalization factor writes as
\begin{equation}
    A = \frac{\beta-1}{\pi\alpha^2}\left[1-(1+f_{AO}^2/\alpha^2)^{1-\beta}\right]^{-1}.
\end{equation}
Given this model, the three variable parameters of the PSF are $\bm{\theta_h}=\{v_\phi,r_0,b\}$.

\subsection{Model for the unknown object}
\label{sec:psd-model}

We enforced the constraint support  on the object ($\bm{o}$) by considering that the observed object ($\bm{o}$) in Eq.~\ref{eq:im-form}, of $N$ pixels, has only a subset ($\osmall$; the subscript \gui{s} stands for \gui{small}) of $M<N$ pixels  that are possibly nonzero; their values are our unknowns and their locations are known. In other words, in this work we did not consider that  the support of the object is to be estimated jointly with the other unknowns; we examine the practical estimation of the support and the impact of an imperfect support estimate in Sect.~\ref{s-approximate-support}. We also considered that this \gui{small} object ($\osmall$) is the truncation of a \gui{full} object ($\ofull$), of $N$ pixels, which has a prior probability distribution given below that is stationary in the whole field of view.

Let us introduce the $M \times N$ truncation matrix $\bm{T}$ so that we can write 
\begin{equation} \label{Rien}
    \osmall= \bm{T}\ofull,
\end{equation}
where from now on, $\osmall$ and $\ofull$, as well as $\bm{o}$,  are 1D vectors obtained by stacking columns of the corresponding 2D objects.
The matrix $\bm{T}^t$ is the zero-padding matrix so that we also have\begin{equation} \label{RienBis}
    \bm{o}=\bm{T}^t\osmall. 
\end{equation}

We endowed the full object ($\ofull$) 
with a stationary Gaussian prior described by its mean ($\mofull$) and its covariance matrix ($\Rofull$).
 Because of the stationarity assumption on $\ofull$, 
 $\mofull$ is constant and
 $\Rofull$ is approximately block-circulant with circulant blocks (BCCB), and fully described by the object
PSD ($\bm{S}_o$). 

For the object PSD, we used the following parametric model:
\begin{equation}
S_o(\bm{f}) =   \dfrac{1}{\gamma_o\, (k+f^p)}\label{object_psd_bar},
\end{equation}
where $f=|\bm{f}|$ is the radial spatial frequency. This circularly symmetric model is a slightly modified writing of Matérn's model~\citep{Conan-a-98,Ramani-p-08}.
In this model, $\gamma_o$ sets the global level, $p$ is the  decrease rate at high frequencies, and $k$ gives the breakpoint between the low and high spatial frequency regimes. Note that $k> 0$ is necessary to ensure a finite value of the PSD at the null frequency but that the value of $k$ has very little influence on the subsequent restoration with this PSD model, because regularization is not needed or effective in the very low spatial frequencies.

In previous works~\citep{Fetick-a-20,Yan-a-23}, attempts to estimate hyper-parameter $p$ jointly with the other parameters has been shown to strongly decrease PSF parameter estimation accuracy. Therefore, in this study too we chose to work in a ``mostly unsupervised'' mode, where $p$ is fixed to a standard value.
In the case of 
satellite observation a standard value for $p$ would be around $2.5$--$2.6$~\citep{Yan-a-23}. For
astronomical observations of asteroids, a well-fitting empirical value is around $p=3$,  which corresponds to the decrease in the squared envelope of the Fourier Transform of a disk and is also the value used in~\cite{Fetick-a-20}.

\subsection{Marginal MAP estimator with object support}

Let us recall that the objects $\bm{o}$ and $\ofull$ have $N$ pixels whereas $\osmall$ has only $M$ pixels: 
\begin{equation}\label{eq_supfull}
    \bm{i} = \bm{H}\bm{T}^t\osmall + \bm{n}.
\end{equation}

\noindent Given that the full object is Gaussian with mean $\mofull$ and covariance $\Rofull$, the small object ($\osmall$) is also Gaussian with mean $\mosmall=\bm{T}\mofull$ and covariance $\Rosmall=\bm{T} \Rofull \bm{T}^t$. 

 Since the noise is modeled as Gaussian and independent from the object, the image $\bm{i} = \bm{H}\bm{T}^t\osmall + \bm{n}$ is also Gaussian with mean $\bm{m_{i}} = \bm{HT^tT} \mofull$ and covariance $\bm{R_{i}} = \bm{HT^tT}\Rofull\bm{T^tTH^t} +\bm{R_n}$. Therefore, the marginal (with respect to the object) likelihood writes
as
\begin{equation}
    p(\bm{i}|\bm{\theta})
    = (2\pi)^{-N/2} \det(\bm{R_{i}})^{-1/2} \exp \left( -(\bm{i}-\bm{m_{i}})^t\bm{R_{i}}^{-1}(\bm{i}-\bm{m_{i}})/2 \right)
    \label{marginal_llk_sup}
.\end{equation} 

Regarding the unknown parameters (levels $\gamma_o$, $\gamma_n$, PSD shape $k$, $p$ and PSF $r_0$, $ v_\phi$), given that we do not have additional knowledge, we included a separable uniform prior on given intervals denoted by $\pi(\bm{\theta})$.
The posterior density for the parameters, marginal with respect to the object is then
\begin{equation}
    f(\bm{\theta}|\bm{i}) \propto \pi(\bm{\theta}) \det(\bm{R_{i}})^{-1/2} \exp \left( -(\bm{i}-\bm{m_{i}})^t\bm{R_{i}}^{-1}(\bm{i}-\bm{m_{i}})/2 \right)
    \label{posterior_marg_sup}
,\end{equation}
and the anti-log-likelihood, within the prior intervals, reads as
\begin{align}
    {\cal{J}}(\bm{\theta}) = \ln \det(\bm{R_i}) + (\bm{i}-\bm{m_i})^T\bm{R_i}^{-1}(\bm{i}-\bm{m_i})
    \label{anti_log_posterior_marg_sup}
\end{align}
up to a constant term and a positive factor.

We chose to use the marginal MAP estimator, meaning that we aimed to find the parameters $\bm{\theta}$ that maximize the marginal likelihood given in Eq.~(\ref{posterior_marg_sup}) or minimize the criterion given by Eq.~(\ref{anti_log_posterior_marg_sup}). This requires substantial algorithmic modifications with respect to the implementation of the marginal MAP estimator described in~\cite{Fetick-a-20}, where all computations were performed in the discrete Fourier domain. These modifications are described in detail in the following subsections.

\subsection{Suppression of one variable to be estimated}
\label{sec:mu}

\cite{Blanc-a-03b} and~\cite{Blanco-a-11} have noted that for a homogeneous noise of variance $1/\gamma_n$ and an object PSD proportional to $1/\gamma_o$ the marginal criterion can be expressed as a function of the reduced variable $\mu=\gamma_n/\gamma_o$. This simplification also stands for the marginal criterion with support constraint, allowing the removal of one variable in the optimization. Indeed, $\mu$ being set, there exists an analytical solution in the variable $\gamma_n$ that minimizes the criterion. We defined $\Rofull=\gamma_o^{-1}\overline{\Rofull}$ to factorize the dependence in $\gamma_o$ from the covariance. We thus defined the following covariance matrix, incorporating the reduced variable $\mu$:
\begin{equation}
    \bm{R_\mu} = \mu\bm{HT^tT}\overline{\Rofull}\bm{T^tTH^t} +\bm{I_N}
    \label{R-mu}
.\end{equation}
The marginal criterion of Eq.~\ref{anti_log_posterior_marg_sup} becomes
\begin{equation}
    {\cal{J}}(\bm{\theta}) = \ln\det(\bm{R_\mu}) - N\ln\gamma_n + \gamma_n(\bm{i}-\bm{m_i})^T\bm{R_\mu}^{-1}(\bm{i}-\bm{m_i})
.\end{equation}
This equation has an analytical solution for $\gamma_n$, for example\begin{equation}
    \frac{\partial\cal{J}}{\partial\gamma_n} = 0 \Longleftrightarrow \gamma_n^{-1} = \frac{1}{N}(\bm{i}-\bm{m_i})^T\bm{R_\mu}^{-1}(\bm{i}-\bm{m_i})
.\end{equation}
This solution can be inserted inside the criterion \citep{giovannelli-96}, and we finally obtain\begin{equation}
    {\cal{J}}(\bm{\theta}) = \ln\det(\bm{R_\mu}) + N\ln\left(  (\bm{i}-\bm{m_i})^T\bm{R_\mu}^{-1}(\bm{i}-\bm{m_i})\right)
    \label{critere-reinjecte}
,\end{equation}
where we ignore the constant terms in $\cal{J}(\bm{\theta})$ as they do not impact the position of the minimum. Considering the PSF model of Sect.~\ref{sec:psf-model} and the object PSD model of Sect.~\ref{sec:psd-model}, the sought parameters are finally
\begin{equation}
    \bm{\theta} = \{\mu,\bm{\theta_h},\bm{\theta_o}\} = \{\mu,v_\phi,r_0,b,k\}
.\end{equation}

\subsection{Computational aspects}
\label{Sec:Compute}

The criterion in Eq.~(\ref{critere-reinjecte}) to be computed and minimized involves the determinant and the inverse of the $N \times N$ matrix $\bm{R_{i}}$. Unlike in numerous existing works~(in particular \citealt{Orieux-a-10, Giovannelli-a-08,Blanco-a-11,Fetick-a-20}),
$\bm{R_{i}}$ cannot be simply manipulated using fast Fourier transforms because of its structure (non-BCCB).  For the sake of brevity, let us note $\bm{P}$ the $M \times M$ matrix defined as
\begin{equation}
\label{eq:definition-P}
    \bm{P} = (\mu\bm{T}\overline{\Rofull}\bm{T^t})^{-1}+\bm{TH^tHT^t} 
.\end{equation}
To reduce computation time, based on Weinstein–Aronszajn identity, we write the determinant as
\begin{align}
\label{eq:detRi}
    \det(\bm{R_\mu}) &= \det(\mu\bm{HT^tT}\overline{\Rofull}\bm{T^tTH^t} +\bm{I_N}) \nonumber \\
    &= \det(\mu\bm{T}\overline{\Rofull}\bm{T^tTH^tHT^t} +\bm{I_M}) \nonumber \\
    &= \det(\mu\bm{T}\overline{\Rofull}\bm{T^t}) \, \det(\bm{P}).
\end{align}
Regarding the second term of Eq.~\protect\ref{critere-reinjecte}, the inverse of the covariance $\bm{R_\mu}$ of Eq.~\protect\ref{R-mu} can be written using the Woodbury identity: 
\begin{equation}
    \bm{R_\mu}^{-1} = \bm{I_N} - \bm{HT^tP}^{-1}\bm{TH^t}
    \label{eq:inverse-ri}
.\end{equation}%
In practice, the computation of the criterion\,(\ref{critere-reinjecte}) does not require the full knowledge of $\bm{R_\mu}^{-1}$ but only requires
\begin{align}
    \bm{R_\mu}^{-1}(\bm{i}-\bm{m_i}) 
        & = (\bm{i}-\bm{m_i}) - \bm{HT^t } \bm{P}^{-1} \, \bm{TH^t}(\bm{i}-\bm{m_{i}}) \nonumber\\
        & = (\bm{i}-\bm{m_i}) - \bm{HT^t u},
\end{align}
where $\bm{u}= \bm{P}^{-1} \, \bm{TH^t}(\bm{i}-\bm{m_{i}})$ is the solution of the system $\bm{P} \, \bm{u}= \bm{TH^t}(\bm{i}-\bm{m_{i}})$.
We thus used a system solver based on Cholesky factorization of $\bm{P}$.

We then had to only deal with the determinant, inverse,  and system of size $M \times M$ instead of the significantly bigger $N \times N$ ones. In practice $N/M \gtrapprox 10$ since one wants to consider an image of at least 3 times the object size in each direction. We have found that an evaluation of the criterion has a complexity of $\sim M^2$, so the computation time for $N/M \gtrapprox 10$ would be at least a factor of $100$ higher. It would also require a much higher memory usage. The reduction of the problem size from $N\times N$ to $M\times M$ thus appears to be an important computational simplification. Regarding the Cholesky resolution for $\bm{u}$, it allows us to save about $30\%$ of the total computation time with respect to a simple inversion of $\bm{P}$.

To compute the small ($M\times M$) matrix $\bm{P}$ in Eq.~\protect\ref{eq:definition-P}, we needed to compute truncated versions of $N\times N$ matrices $\bm{H^tH}$ and $\Rofull$: the former is a convolution matrix with the autocorrelation of the PSF, and the latter is the prior correlation of the (full) object.
Both of them are BCCB matrices, so they can be manipulated through the inverse Fourier transform of the squared modulus of the optical transfer function and through the object's prior PSD, respectively. 
Then, $\bm{TH^tHT^t}$ and $\bm{T}\Rofull\bm{T^t}$ were obtained by extracting the rows and columns of the latter that correspond to pixels within the support. The support being fixed, the relevant indices for pixels within the support are precomputed once for all, making the computation fast and efficient.

\section{The data}

\subsection{VLT/SPHERE/ZIMPOL}

SPHERE/ZIMPOL \citep{Beuzit-a-19,schmid2018sphere,thalmann2008sphere} is a powerful polarimetric visible imaging instrument mounted at the VLT Unit Telescope~3. SPHERE is equipped with the SAXO \citep{Petit-a-16} 
AO system made of a $41\times 41$ deformable mirror and a visible Shack-Hartmann spatially filtered to mitigate measurement aliasing. The system provides images of an exquisite resolution at visible wavelengths. 

\subsection{Vesta observed with VLT-SPHERE}
The SPHERE/ZIMPOL instrument has been used between May 2017 and September 2019 to observe the major asteroids of the Main Belt through the ESO Large Program ID 199.C-0074 (PI Pierre Vernazza; \citealt{vernazza2021-large-program}). The asteroid 4-Vesta is one of the biggest of them, well known thanks to the in situ imaging with the NASA/Dawn probe. It is consequently an excellent candidate to test our post-processing techniques on experimental AO-corrected images. It will be the main asteroid used to validate our methods, in both simulated and experimental data. Experimental images of other asteroids, 130-Elektra and 216-Kleopatra, are processed in Appendix~\ref{s-appendix}.

\subsection{Simulation tools and data}

\begin{figure}[!htbp]
\centerline{\includegraphics[width=0.9\linewidth]{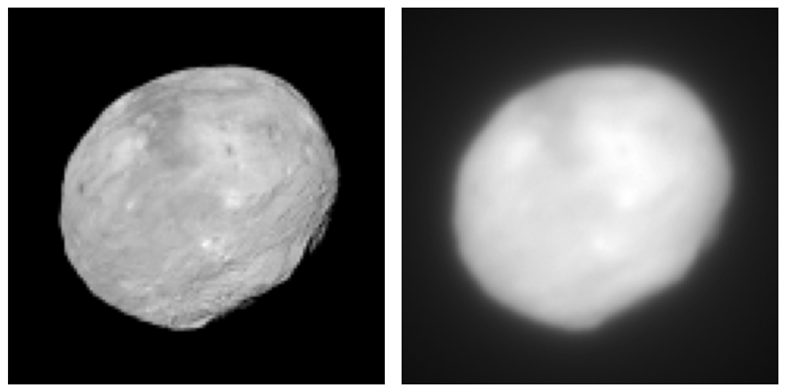}}
\caption{\textit{Left}: Synthetic view of the asteroid Vesta using the OASIS simulator. \textit{Right}: Simulation of a SPHERE observation made by convolving the OASIS image with a PSF generated with PSFAO. Both images are cropped from $512\!\times\! 512$ to $256\!\times\! 256$ pixels for better visibility.} %
\label{fig:oasis-simulation}
\end{figure}

In the simulations presented hereafter, the chosen object is a synthetic view of the asteroid Vesta on a dark background built by the OASIS software of~\cite{Jorda-p-10} that we used in previous works~\citep{Fetick-a-20,Yan-a-23}. The PSF was simulated with the PSFAO model described in Sect.~\ref{s-method} and set up 
with the VLT/SPHERE instrumental parameters (see Table~\ref{tabparamAO}). Currently, the spider is not taken into account for simplicity, but could be implemented into the static part of the PSF. The observation is simulated using the imaging Eq.~\ref{eq:im-form}. As for actual VLT/SPHERE data, the OASIS object is oversampled with respect to the Shannon criterion. We thus binned it by a factor $2\times 2$ in order to reach the sampling of $2.38$ after PSF convolution, still fulfilling the Shannon criterion, and thus without any loss of information for the simulated image. The OASIS synthetic object is then convolved by a PSF computed with the PSFAO model with parameters $r_0 = 0.14$\,\si{\meter}, $b=0.05$\,\si{\radian\squared\meter\squared} and $v_{\phi} = 1.5$\,\si{\radian\squared} at the imaging wavelength $\lambda = 646$\,\si{\nano\meter}, which correspond to realistic turbulence and correction conditions at VLT/SPHERE \citep{Fetick-a-19b}. These parameters are referred as the ``true PSF parameters'' for our simulation, and yield a Strehl ratio  $S_\text{true}=19.3\%$. The final size of data is $N\!=\!512\!\times\! 512$ pixels. 
Finally, photon noise and readout noise are added to the computed image to obtain a realistic S/N on the simulation. All the simulation parameters are gathered in Table~\ref{tabparamAO} and the OASIS input object is shown along with the resulting AO-corrected image in Fig.~\ref{fig:oasis-simulation}.

\begin{table}[!htbp]
    \caption{Simulation parameters.}
    \centering
      \begin{tabular}{ | l | c | c | }
         \hline
         Parameter & Value & Unit\\ \hline
         Primary diameter & 8.2 & \si{\meter} \\
         Linear central obstruction & 14 & $\%$ \\
         Number actuators across diameter & 40 & $-$ \\
         ZIMPOL filter & N\_R & $-$ \\
         Sampling (with binning $2\times 2$) & 2.38 & $-$ \\ 
         \hline
         Fried parameter $r_0$ & 0.14 & \si{\meter} \\ 
         Residual phase variance $v_{\phi}$ & 1.5 & \si{\radian\squared} \\
         AO constant $b$ & 0.005 & \si{\radian\squared}\si{\meter\squared} \\
         \hline
         Object total flux & $8.0\times10^{8}$ & photon\\
         Photon noise & Yes & $-$\\
         Readout noise standard deviation& 20 & e$^{-}/$pix\\
         Number of pixels in object & 5847 & pix\\
         \hline
       \end{tabular}    
       \tablefoot{\textit{Top}: VLT/SPHERE/ZIMPOL actual parameters. \textit{Middle}: PSF model parameters for the simulation. \textit{Bottom}: Object and S/N parameters to match the Vesta observation by VLT/SPHERE on June 8, 2018.}
    \label{tabparamAO}
\end{table}

\section{Reconstruction results on simulated astronomical images}
\label{s-simul}

\subsection{Proof of concept: Results based on the true object support}

Using the simulations presented below, we validated the proposed method assuming that we know the exact object support. This assumption will be relaxed in the next subsection. 

The PSF and PSD parameters were estimated following the proposed method except for the object PSD power, which was fixed to $p=3$. This value was chosen according to the discussion in Sect.~\protect\ref{sec:psd-model}, and is close to the best-fit value on the PSD of the true object of Fig~\ref{fig:oasis-simulation}, equal to $p=2.97$.
In this paper the mean object $\mofull$  is estimated to the average value of the image. 

The free parameters of the minimization procedure are initialized as follows:
\begin{itemize}

    \item $r_0=20$\,cm, $v_\phi=0.5$\,rad$^2$, and $b=10^{-3}$\,rad$^2$m$^2$, which corresponds to a sharp PSF (a weak turbulence regime and a good correction);%

    \item $k=1$ pix (in the discrete Fourier domain, with the frequency $f$ of Eq.~\ref{object_psd_bar} also in pixels);

    \item $\mu=\gamma_n/\gamma_o$ where $\gamma_o$ is initialized as the inverse of the flux (total number of photons in the image) squared and $\gamma_n$ is initialized as the inverse of the noise variance. This variance is estimated on the high frequencies of the image, above the cutoff frequency of the telescope. Formally it writes $1/\gamma_n=\left< |\text{FT}(i)|^2 \right>_{HF}$, where $\left< \,\cdot\, \right>_{HF}$ denotes the average over the frequencies above the telescope cutoff. With the given S/N conditions it gives the following estimations: $\gamma_o=4.08\times 10^{-13}$ photon$^2$ and $\gamma_n=2.97\times 10^{-4}$. Then it follows $\mu=7.29\times 10^8$ as an initial guess.

\end{itemize}

\begin{figure}[htbp]
\centerline{\includegraphics[width=\linewidth]{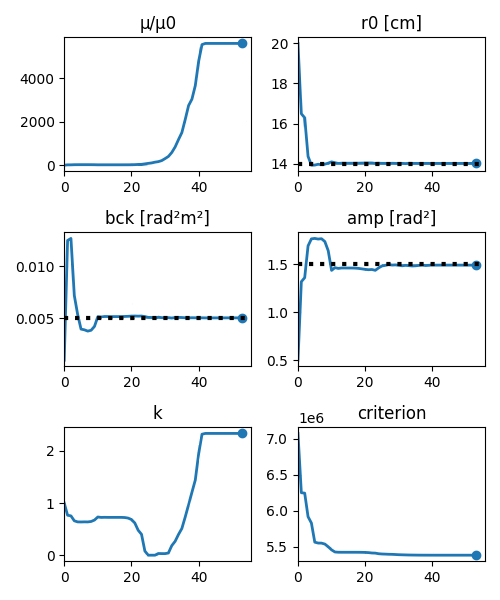}}
\caption{Convergence of the parameters $\bm{\theta}$ and criterion versus the minimization iterations, in the case of true support and a high S/N. The true value of the PSF parameters is indicated by the dashed black lines.}
\label{fig:convergence_true_support}
\end{figure}

The minimization algorithm (\texttt{fmin\_l\_bfgs\_b} from SciPy) is run on the marginal criterion of Eq.~\ref{anti_log_posterior_marg_sup}. In our study, it converged to the solution in 54 iterations, which took about 15 minutes on an ordinary laptop. 
The adopted stopping condition was that the relative difference between the last two iterations of the criterion be less than $10^{-12}$. Figure \ref{fig:convergence_true_support} shows the evolution of parameters along the iterations.

The three PSF parameters $\bm{\theta_h}=\{v_\phi,r_0,b\}$ converged in fewer than 20 iterations toward their final values and were stable up to the end of the minimization process. 
These parameters are retrieved with a very high accuracy, with less than $1\%$ of relative error on each one. 
All values at convergence are summarized in  Table~\ref{tab:support_true}. These values yield an estimated PSF with a Strehl ratio of $S_\text{support}=19.3\%$ at the observing wavelength, corresponding to the Strehl ratio's true value. 
These results validate the accuracy of the PSF estimation method in the case of a high S/N and granted that the true support of the object is provided. 

\begin{table}
    \caption{Parameters $\bm{\theta}$ for true support and a high S/N.}
    \centering
    \begin{tabular}{c|c|c|c|c}
        Parameter & True & Init & Prior bounds & Estimated\\
        \hline\hline
        $r_0$ [cm] & 14 & 20 & $5-40$ & $14.01$ \\
        $v_\phi$ [rad$^2$] & 1.5 & 0.5 & $0-4$ & $1.4996$ \\
        $b$ & 0.005 & $10^{-3}$ & $0-0.05$ & $0.0050$ \\
        $\mu/\mu_0$ & $-$ & $1$ & $10^{-6}-10^6$ & $7594$ \\
        $k$ & $-$ & $1$ & $10^{-3}-10^3$ & $4.38$\\
    \end{tabular}
    \label{tab:support_true}
\end{table}

\subsection{Comparison with the no-support PSF estimation}

To quantify the contribution of the support constraint, we compared the results with the method of PSF estimation without support constraint as described in \cite{Fetick-a-20}. The no-support method is fed with exactly the same inputs as the method presented here, namely: the simulated data, the PSF model, the PSD model, the initial guess on parameters parameters. The no-support algorithm converges toward the following, notably less precise estimation: $r_0=18.4$\,cm, $b=0.016$\,rad$^2$m$^2$, and $v_\phi=1.64$\,rad$^2$. 
The resulting Strehl ratio is $S_\text{no-support}=17\%$. The relative error on the estimated Strehl is thus 
    $\varepsilon = {|S_\text{no-support}-S_\text{true}|}/{S_\text{true}} = 12\%$.
This lower quality on the estimated PSF illustrates the positive impact of the support constraint on the estimation quality. 
A comparative view of estimations with and without the support is given in Table~\ref{tab:comparaisons}.

\begin{table}
    \caption{Estimated parameters with and without the true support.}
    \centering
    \begin{tabular}{c|c|cc|cc}
    \multicolumn{1}{c|}{\multirow{2}{*}{Parameters}} & \multicolumn{1}{c|}{\multirow{2}{*}{True}} & \multicolumn{2}{c|}{With support}                           & \multicolumn{2}{c}{Without support}                        \\ \cline{3-6} 
    \multicolumn{1}{c|}{}                            & \multicolumn{1}{c|}{}                      & \multicolumn{1}{c|}{Est} & \multicolumn{1}{c|}{Err} & \multicolumn{1}{c|}{Est} & \multicolumn{1}{c}{Err} \\ \hline\hline
     $r_0$ [cm] & 14 & \multicolumn{1}{c|}{14.01} & 0.7\% & \multicolumn{1}{c|}{18.40}  & 31.4\%\\ 
     $v_\phi$ [rad$^2$] & 1.5 & \multicolumn{1}{c|}{1.4996} & 0.03\% & \multicolumn{1}{c|}{1.64} & 9.3\% \\ 
     $b$ & 0.005 & \multicolumn{1}{c|}{0.0050} & <0.1\% & \multicolumn{1}{c|}{0.016} & 220\% \\ 
     Strehl ratio & 19.3\% & \multicolumn{1}{c|}{19.3\%} & <0.3\% & \multicolumn{1}{c|}{17\%} & 12\%
    \end{tabular}
    \label{tab:comparaisons}
\end{table}

\subsection{Toward an operational use: Results from using an approximate object support\label{s-approximate-support}}

\begin{figure}[!htbp]
    \centerline{\includegraphics[width=0.5\linewidth]{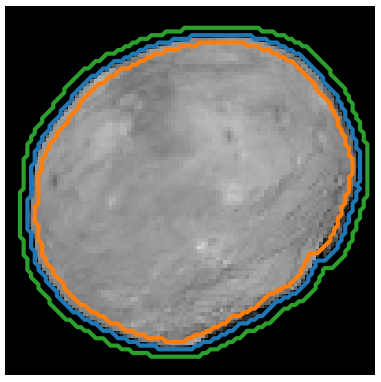}}
    \caption{OASIS synthetic object overplotted with the different supports considered in the paper: true support (blue) of size 5847 pixels, support dilated by 2 pixels at the edges (green) of size 6564 pixels, and support eroded by 2 pixels at the edges (orange) of size 5162 pixels.}
    \label{fig:support-erode-dilate}
\end{figure}

\begin{figure}[htbp]
\centerline{\includegraphics[width=\linewidth]{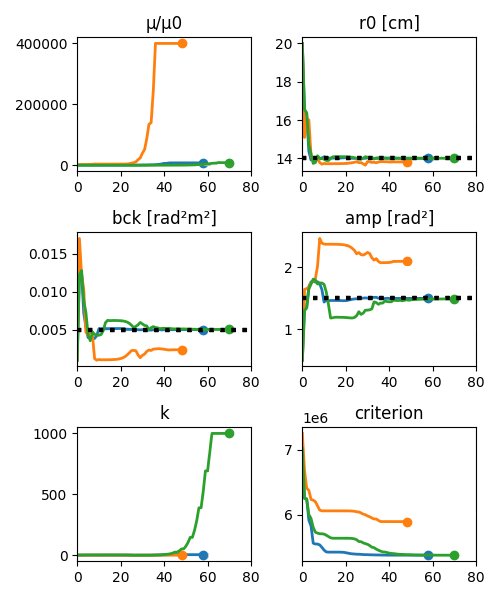}}
\caption{Convergence of the parameters $\bm{\theta}$ and criterion versus the minimization iterations, for different supports: true support (blue), eroded support (orange), and dilated support (green). The true value of the PSF parameters is indicated by the dashed black lines.}
\label{fig:convergence_vs_support}
\end{figure}

The support is a strong prior knowledge on the object provided to the marginal criterion. To relax this constraint, we evaluated the behavior of our method using a support that is either larger or smaller than the true object support. We did this by respectively dilating and eroding the true object support by $2$ pixels (almost $1\,\lambda/D$), as shown in Fig.~\ref{fig:support-erode-dilate}. 
Table \ref{tab:support} and Fig.~\ref{fig:convergence_vs_support} summarize the results for the three choices of support. 
We see that, in practice, the slightly dilated support does not change significantly the estimation of the PSF parameters $r_0$ and $v_\phi$, 
which also reflects in little change in the computed Strehl ratio, with a relative error on the estimated Strehl of $\varepsilon = {|S_\text{dilated}-S_\text{true}|}/{S_\text{true}} = 1\%$ for the dilated support. 
In contrast, an eroded support leads to the aberrant value of $v_\phi=2.1$ rad$^2$. This is actually expected. Indeed the erosion of the support forces some object pixels to be null (assumed object's support smaller than reality) so the algorithm tries to enlarge the PSF with a high $v_\phi$ so as to match the image flux distribution. However, the $r_0$ is estimated quite accurately since the support constraint on an important part of the image is a prior that adds strong information on the outer side of the PSF, that is, the turbulent halo parameterized by $r_0$. 
Globally, the parameter estimation with an eroded support
results in a significant error on the Strehl ratio, with $\varepsilon = {|S_\text{eroded}-S_\text{true}|}/{S_\text{true}} = 28\%$.

These simulations suggest that our method can be applied to experimental images, for which the exact support is not known, provided that it is conservative, in the sense that it may be slightly larger than the true support but should not be smaller. Such an approximate support can be estimated, for example, from a previous deconvolved image without a support constraint or, in the case of objects with sharp edges such as asteroids, simply by a judicious thresholding of the image, as in~\cite{Berdeu-a-24}.

\begin{table}
    \caption{Estimated parameters for the eroded, true, and dilated support.}
    \centering
    \begin{tabular}{c|c|c|c}
        Param & Eroded & True & Dilated\\
        \hline\hline
        $r_0$ [cm] & 13.8 & 14.01 & 14.01 \\
        $v_\phi$ [rad$^2$] & 2.099 & 1.4996 & 1.491 \\
        $b$ [rad$^2$m$^2$] & 0.0024 & 0.0050 & 0.0050 \\
        $\mu/\mu_0$ & 398790 & 7594 & 8289 \\
        $k$ [pix$^{-p}$] & 0.45 & 4.38 & 1000 \\
        Strehl ratio & 13.8\% & 19.3\% & 19.5\%
    \end{tabular}
    \label{tab:support}
\end{table}

\subsection{Influence of the noise level}

\begin{figure}[htbp]
    \centerline{\includegraphics[width=\linewidth]{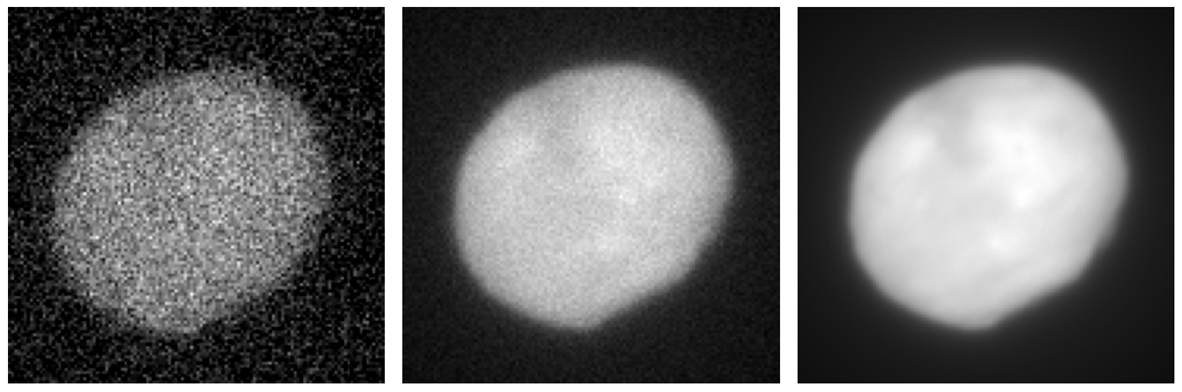}}
    \caption{Images for three different S/N levels set by adjusting the flux of the simulation with respect to the flux ($F$) of the actual observation defined in Table~\ref{tabparamAO}. From \textit{left to right}: Low S/N (F/1000), medium S/N (F/100), and high S/N (F). Photon and readout noises are considered.}
    \label{fig:snr}
\end{figure}

\begin{figure}[htbp]
\centerline{\includegraphics[width=\linewidth]{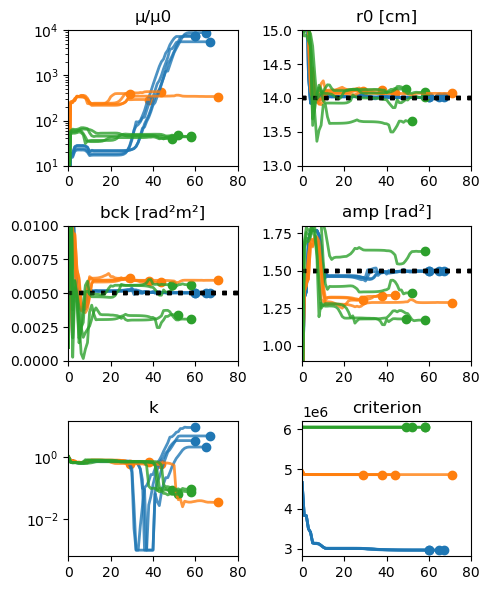}}
\caption{Convergence of the parameters $\bm{\theta}$ and criterion versus the minimization iterations, for different fluxes: high-flux photons ($F=8\times 10^8$; blue), medium-flux photons ($F/100$; orange), and low-flux photons ($F/1000$; green). Four realizations of noise are considered for each flux level. The true value of the PSF parameters is indicated by the dashed black lines.
}
\label{fig:convergence_vs_flux}
\end{figure}

Our parametric marginal method with support constraint has also been tested with different S/N levels to assess its sensitivity to noise. The initial flux of the object $F=8\times 10^8$ photons generate high S/N images. This flux is divided by a factor  of$100$ and $1000$ to respectively generate medium S/N and low S/N images, as seen in Fig.~\ref{fig:snr}. Results of the PSF estimation are shown in Fig.~\ref{fig:convergence_vs_flux} and Table~\ref{tab:snr}. At high S/N, the estimated PSF parameters are close to their true values. 
The estimation quality of $v_\phi$ degrades gracefully with the S/N decrease, and the error on this parameter is about $12.3\%$ for the medium S/N case. The $r_0$ estimation quality is extremely robust to an S/N decrease, and remains very good for all S/Ns (RMS variation of $1.9$\,mm at low S/Ns),
which can be explained by the fact that with our method, this parameter is estimated from the image halo extension around an object with known support.
These results suggest that the algorithm is reasonably robust to noise.
As shown in~\protect\citep[Tables~7.1 and 7.3, Chap.~7]{Yan-t-23} in slightly different conditions, this robustness is not achieved without the support constraint.

\begin{table}
\caption{Estimated parameters for high, medium, and low S/Ns.}
    \centering
    \begin{tabular}{@{}c|c|c|c@{}}
        Param & High S/N & Medium S/N & Low S/N\\
        \hline\hline
        $r_0$ [cm] & $14.01 \,\pm 0.00$ & $14.09 \,\pm 0.02$ & $13.97 \,\pm 0.19$\\
        $v_\phi$ [rad$^2$] & $1.497 \,\pm 0.001$ & $1.315 \,\pm 0.019$ & $1.333 \,\pm 0.185$\\
        $b$ & $0.005 \,\pm 0.000$ & $0.006 \,\pm 0.000$ & $0.004 \,\pm 0.001$\\
    \end{tabular}
    \tablefoot{The results are presented as average $\pm$ standard deviation, computed on 4 noise realizations for each S/N case.}
    \label{tab:snr}
\end{table}

\subsection{Short conclusion on the simulated data}

As a short conclusion, the marginal PSF estimation performs with very high accuracy in the ideal case of a perfectly known support and high S/N, making the estimator consistent. The computation time of the marginal likelihood can yet be made reasonable: $\sim30$\,min on a laptop for $M\simeq 5800$ pixels.
The method still works in operational case at lower S/Ns or with a slightly overestimated object support. In all cases, the Fried parameter $r_0$ is estimated with good accuracy as the support constraint of the method is a strong prior information on the halo. However, one must ensure not to underestimate the support, as it strongly alters the estimation toward a higher residual phase variance $v_\phi$.

\section{Results on experimental astronomical images}\label{s-expe}
\label{sec:experimental}

\begin{figure}[htbp]
    \centerline{\includegraphics[width=\linewidth]{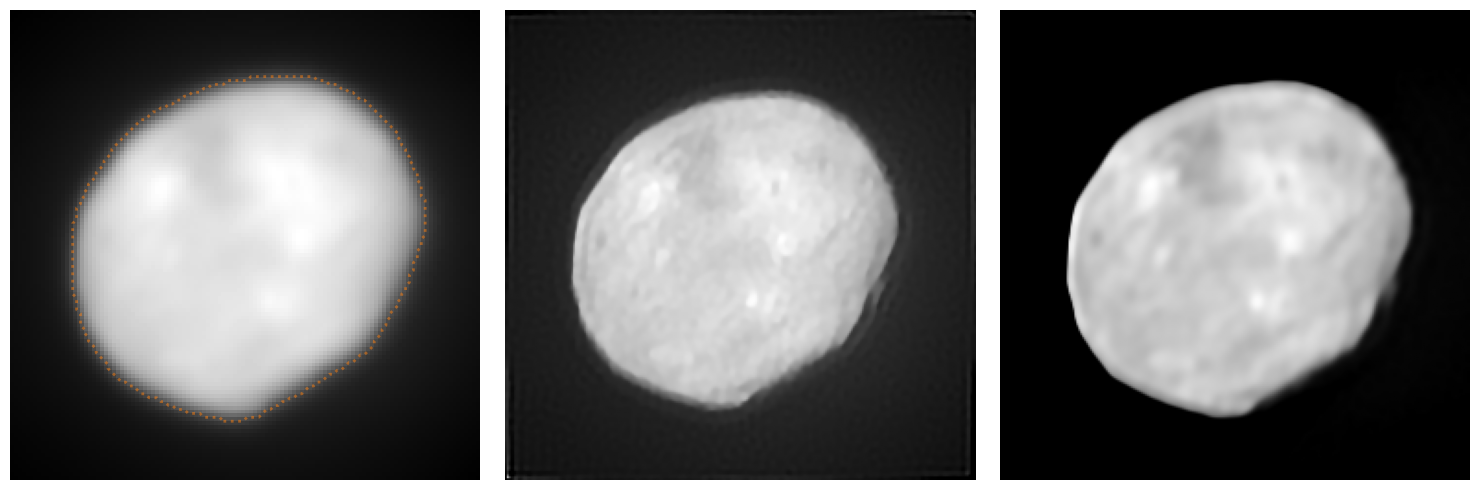}}
    \caption{\textit{Left}: SPHERE/ZIMPOL image of the asteroid 4-Vesta on June 8, 2018 (data timestamp 2018-06-08T05\_27\_05.809). \textit{Center}: Deconvolution from \cite{vernazza2021-large-program}. \textit{Right}: Deconvolution using the PSF estimated with our marginal approach.}
    \label{fig:sphere-deconv}
\end{figure}

4-Vesta has been observed with SPHERE on June 8, 2018 (see Fig.~\ref{fig:sphere-deconv}) with the $N\_R$ filter centered at $645.9$ nm. The ZIMPOL imager is sampled at $4.76$\,pixels per $\lambda/D$ at this wavelength. The image is binned $2\times 2$ to reduce the support size by a factor of 4 without loss of information since the Shannon condition is still fulfilled.

A support is estimated on the binned image by selecting all pixels above $35\%$ of the maximum value of the image. The resulting support has a size of 6068 pixels, this size is in between the size of the true support from the simulated OASIS image and the one of the dilated support considered in Sect.~\ref{s-approximate-support}. Thus, we might slightly over-estimate the support, which is safer than under-estimating it according to Sect.~\ref{s-approximate-support}.

\begin{figure}[htbp]
\centerline{\includegraphics[width=\linewidth]{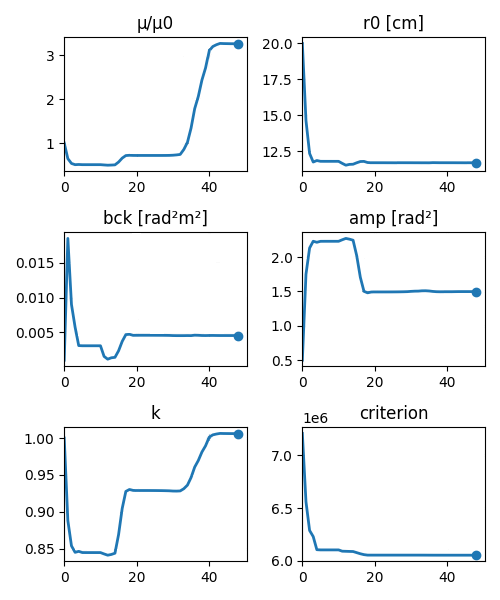}}
\caption{Convergence of the parameters $\bm{\theta}$ and criterion versus the minimization iterations, for the VLT/SPHERE image of the asteroid Vesta.}
\label{fig:sphere-convergence}
\end{figure}

\begin{table}
    \caption{Estimated parameters for the VLT/SPHERE image of Vesta.}
    \centering
    \begin{tabular}{c|c}
        Param & Value\\
        \hline\hline
        $r_0$ [cm] & 11.7 \\
        $v_\phi$ [rad$^2$] & 1.499 \\
        $b$ [rad$^2$m$^2$] & 0.005 \\
        $\mu/\mu_0$ & 3.267 \\
        $k$ [pix$^{-p}$] & 1.006 \\
    \end{tabular}
    \label{tab:sphere-param}
\end{table}

The marginal algorithm with support constraint converged toward the solution $r_0=11.7$ cm and $v_\phi=1.499$ rad$^2$. The estimated $r_0$ translates into a seeing of $1.12$\,arcsec (at $500$\,nm and along the line of sight). Paranal's statistics found by fitting a set of 67 VLT PSF with our PSF model gives a median seeing of $0.83$\,arcsec (at $500$\,nm at zenith) with excursion within the range $0.5 - 1.75$ arcsec \citep{Fetick-a-19b}. Our $r_0$ estimation thus appears to be consistent with the statistics. Regarding the $v_\phi$ parameter, it does not depend only on the atmospheric conditions but also on the performance of the AO system, sensitive to the wavefront sensor noise, the wind speed versus loop frequency, the object angular size, and to possible low wind effects. All these causes make it more difficult to conclude on this parameter. However, we can compute the resulting Strehl ratio, which is $S=16.3\%$ here, and is compatible with  earlier SPHERE simulations and observations: \cite{fusco2016saxo} studied the performance of SPHERE and find Strehl ratio at $1.6$ um between $60\%$ and $75\%$. Using the Marechal approximation (thus underestimating low Strehl ratios), transposition at $645$ nm gives Strehl ratios from $4\%$ to $17\%$. 

After the estimation of the  parameters has been performed, the object can be restored with a quadratic regularization using the estimated object PSD and noise level, with the possible additions of a positivity and support constraints. Alternatively, in the case of sharp-edge objects such as the ones in the SPHERE images of this paper, one can use an edge-preserving deconvolution algorithm such as MISTRAL~\citep{Mugnier-a-04}. The advantage of this deconvolution method is the $L2\!-\!L1$ penalization on the gradient of the object. The $L2$ norm smoothes out the noise (and keeps the differentiability of the criterion in zero), whereas the $L1$ norm allows sharp edges on the estimated object. Moreover a positivity constraint is implemented to force all pixel fluxes to be positive (or null). The algorithm is well suited for sharp-edged objects on dark background, such as planets, asteroids, or satellites. The criterion to be minimized by the deconvolution algorithm writes
 as\begin{equation}
    J_\text{JMAP}(\bm{o}) = \left\Vert \frac{\bm{i}-\bm{o}\star \bm{h}}{\bm{\sigma_n}} \right\Vert^2  + \delta^2\sum_{k,l} \left( \frac{\nabla \bm{o}_{k,l}/s}{\delta} -\ln\left( 1+ \frac{\nabla \bm{o}_{k,l}/s}{\delta}  \right) \right)
    \label{jmap}
,\end{equation}
with the norm of the gradient of the object
\begin{equation}
    \nabla \bm{o}_{k,l} = \sqrt{(\bm{o}_{k,l}-\bm{o}_{k,l-1})^2 + (\bm{o}_{k,l}-\bm{o}_{k-1,l})^2} ,
\end{equation}
where $h$ is the PSF previously estimated with the marginal method. The summation runs over the pixels $(k,l)$. The noise variance $\sigma_n^2(k,l)$ can be non homogeneous to take into account both detector noise and photon noise. 
It is estimated similarly to the method described in~\cite{Mugnier-a-04}: the detector noise variance is supposed to be calibrated prior to the image acquisition, and the photonic noise variance is estimated as a slightly smoothed version of the image. 

The deconvolution hyper-parameter $\delta$ sets the transition between the $L1$ behavior ($\delta<1$) and $L2$ behavior ($\delta\gg 1$) of the regularization. The $L1$ behavior makes the solution tend toward a piecewise constant result whereas the $L2$ behavior over-smoothes the solution by filtering sharp edges. In this study we set $\delta=1$. The second hyper-parameter of the deconvolution is the scale factor $s$. It acts as a global regularization parameter that weighs the regularization with respect to the data fidelity term. Equation~\ref{jmap} shows that it takes the shape of a normalization factor for the object gradient, and in practice a reasonable value for $s$ is several times the average value of the norm of the image gradient. 
Note that this parameterization of the regularization to simplify the tuning of the global hyper-parameter was proposed in~\cite{Besnerais-a-08}.

The result of the deconvolution is shown in Fig.~\ref{fig:sphere-deconv} (right). Sharp edges of the object are well restored, allowing for an accurate contour extraction that is of importance for astronomers to derive volumes. Details of albedo and surface characterization are sharpened for a better understanding of the surface history. The strong halo visible on the SPHERE raw image is also perfectly removed. Comparing to the reference deconvolution from \cite{vernazza2021-large-program}, one can see that artifacts on the edge of the asteroid, probably related to a mis-estimation of the PSF halo in \cite{vernazza2021-large-program}, are corrected in our deconvolution, and so are noise-like lumps on its surface. Indeed the support constraint in the marginal algorithm allows for a precise $r_0$ estimation (halo of the PSF), which can then be correctly removed by the deconvolution algorithm. A thin bright edge appears on the left side of the deconvolved asteroid. This small artifact might come from a slightly too wide estimated PSF (too small $r_0$ or too large $v_\phi$) or from a deviation of the true PSF from our parametric model. Regarding artifacts on the top and bottom-left edges, we suspect that they come from ZIMPOL preprocessing pipeline, as seen in~\cite{Berdeu-a-24} and \cite{schmid2018sphere}. To illustrate that the method works on other objects, experimental results for additional asteroids are presented in Appendix~\ref{s-appendix}.

\begin{figure}[htbp]
    \centerline{\includegraphics[width=\linewidth]{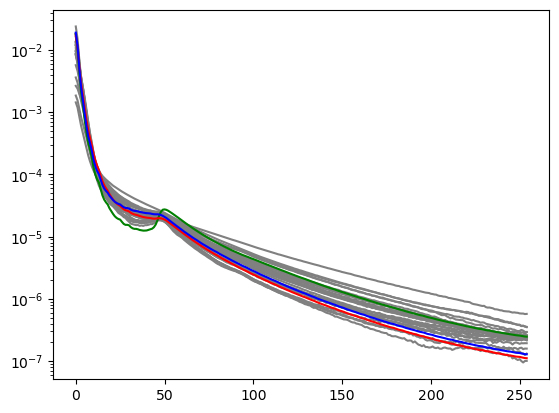}}
    \caption{1D cuts of 25 circularly averaged PSFs measured on a star, taken during the~\cite{vernazza2021-large-program} Large Program (in gray). Estimated PSFs are shown for 4-Vesta (in green), 130-Elektra (in red), and 216-Kleopatra (in blue).}
    \label{fig:psf_comp}
\end{figure}

Finally, Fig.~\ref{fig:psf_comp} presents the PSFs estimated on all experimental data, namely 4-Vesta, 130-Elektra, and 216-Kleopatra (see Appendix~\ref{s-appendix}). As a comparison, we computed 25 PSFs that were acquired in various conditions, in 2017, during the Large Program~\citep{vernazza2021-large-program}. As the parametric model of the PSF provided better results than the experimental PSF for asteroid deconvolution, there was no further PSF acquisition done in the framework of this program, and thus no stellar calibration images were recorded during the nights corresponding to our experimental data. Nevertheless, the estimated PSFs fall well within the range of the 25 experimental PSFs, indicating that they are consistent with experimental observations.

\section{Conclusions}\label{s-conclusion}

The restoration of AO-corrected astronomical or satellite images is generally  a valuable
step toward their exploitation and requires the knowledge of the associated PSFs. An efficient approach to this problem is the so-called  parametric marginal approach, where the PSF is described by a model with few parameters, which are estimated by marginalization, i.e., by integrating the unknown object out of the problem, as in~\cite{Fetick-a-20} and~\cite{Yan-a-23}. 
The main limitation with this approach is a strong decrease in the accuracy that can be observed in difficult observation conditions, notably in the case of noisy
images or poor AO correction performance. 

In this study we combined the parametric marginal approach with a strong constraint available for objects on a dark background, namely their support.
Due to the support constraint, the marginalized likelihood to be optimized 
can no longer be computed cheaply in the Fourier domain. We have shown that the computation of this likelihood can be made to only involve matrices of the size of the object within its support instead of matrices of the size of the whole image, thus making computation time reasonable.
We have demonstrated the effectiveness of the corresponding algorithm using realistic simulations, including ones with an approximate support that can be estimated from the image.

We have shown that the support constraint  allows the estimation of the PSF in cases where the image is too small for the regular marginal method to work, and that it indeed brings a notably improved robustness to the noise. 
Lastly, we applied the method to experimental astronomical images taken with SPHERE on the VLT, after estimating the support directly from the image. The restored image reveals the sharp edges and detailed surface albedo features of the asteroid, enabling astronomers to estimate the global volume of the asteroid as well as the craters' volumes, and thus gain deeper insights into its surface history. 

Perspectives for future studies include algorithmic works to improve the computation speed and to allow the processing of larger images. Another avenue would be to apply the method to satellite images, which often implies rougher observation conditions but also a clearly definable support based on satellite 3D models (when available). Finally, a subject of interest is to estimate the object support jointly with the parameters and the object, following the approach of \cite{Vacar19} and  \citet[see also~\citealt{Ouali24,Chapdelaine17}]{Boissy25}.

\begin{acknowledgements}

The authors dedicate this paper to the memory of their late colleague Jean-Marc Conan, a pioneer of adaptive optics and a friend. Additionally, the authors warmly thank the reviewer for his insightful comments, which significantly helped improve the manuscript.
      Part of this work was conducted within project \emph{PEPR Origins}, reference ANR-22-EXOR-0016, supported by the France~2030 plan managed by Agence Nationale de la Recherche. 
      This work also received financial support from the French government in the framework of the University of Bordeaux's France 2030 program / RRI ORIGINS. 
      L. M. Mugnier, C. Petit and R. Fétick also acknowledge support from the ONERA internal project SUSA.
\end{acknowledgements}

\bibliographystyle{aa} 
\bibliography{marginalwithsupport_final}  

\begin{appendix}

\section{Results on other asteroids and moon detection}\label{s-appendix}

\begin{figure}[htbp]
\centerline{\includegraphics[width=\linewidth]{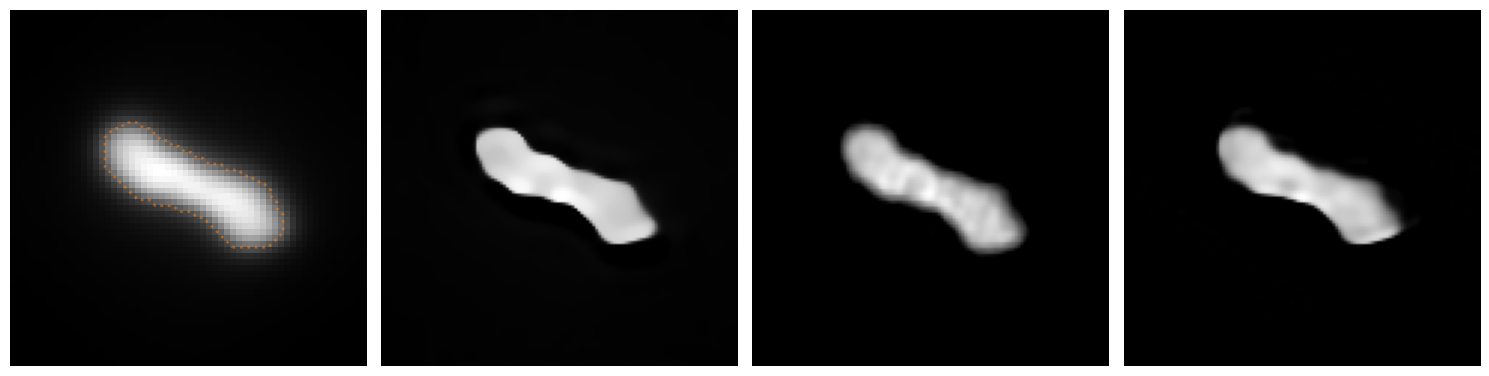}}
\caption{\textit{First image} (from the left): SPHERE/ZIMPOL image of the asteroid 216-Kleopatra on December, 22, 2018 (data timestamp 2018-12-22T05\_49\_27.282) and the estimated support. \textit{Second image}: Deconvolution from \cite{vernazza2021-large-program}. \textit{Third image}: Deconvolution from \cite{Berdeu-a-24}. \textit{Last image}: Deconvolution with our method.}
\label{fig:kleopatra_deconv}
\end{figure}

\begin{figure}[htbp]
\centerline{\includegraphics[width=\linewidth]{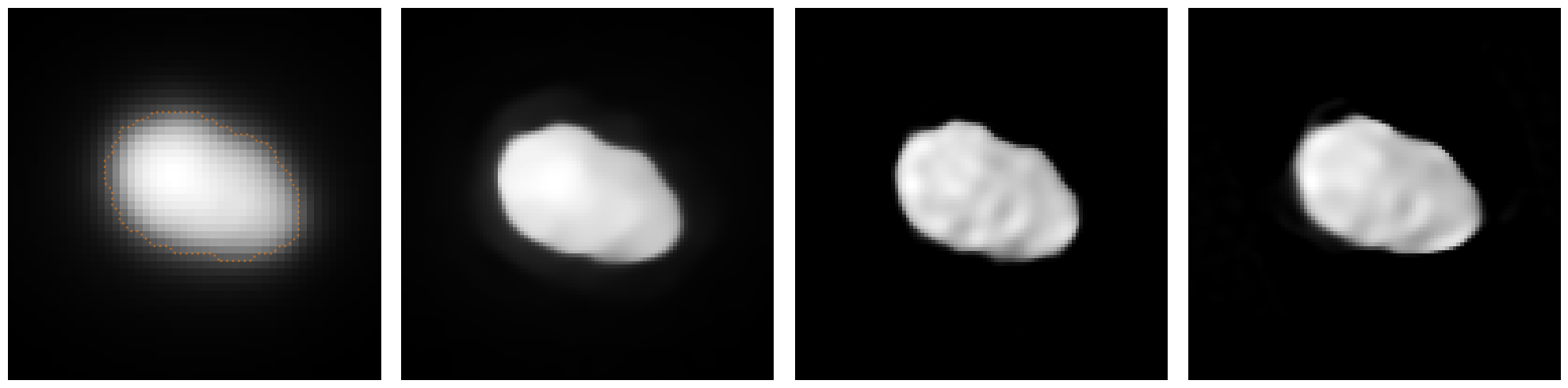}}
\caption{\textit{First image} (from the left): SPHERE/ZIMPOL image of the asteroid 130-Elektra on August 6, 2019 (data timestamp 2019-08-06T05\_44\_36.996) and the estimated support. \textit{Second image}: Deconvolution from \cite{vernazza2021-large-program}. \textit{Third image}: Deconvolution from \cite{Berdeu-a-24}. \textit{Last image}: Deconvolution with our method.}
\label{fig:elektra_deconv}
\end{figure}

To illustrate the versatility of our method, we present in this appendix the results obtained using our marginal approach with a support constraint on two additional images, one of 216-Kleopatra and one of 130-Elektra, taken with VLT/SPHERE/ZIMPOL. 216-Kleopatra and 130-Elektra were observed with SPHERE respectively on December 22, 2018 (Fig.~\ref{fig:kleopatra_deconv}) and August 6, 2019 (Fig.~\ref{fig:elektra_deconv}). Similarly to what we did with 4-Vesta, the support was estimated on the binned image by selecting all pixels above $35\%$ of the maximum value of the image. 

Figure~\ref{fig:kleopatra_deconv} shows the SPHERE/ZIMPOL image and several deconvolutions, one from \cite{vernazza2021-large-program}, one from \cite{Berdeu-a-24}, and one using the PSF estimated with our marginal approach, where a few details have become visible. The marginal algorithm with support constraint converged toward the solution $r_0=16.0$ cm and $v_\phi=1.680$ rad$^2$. The estimated $r_0$ translates into a seeing of $0.83$ arcsec (at $500$\,nm and along the line of sight), which is consistent with the statistics. The resulting Strehl ratio is $S=18\%$, which is compatible with SPHERE observations. In comparison, the deconvolution by \cite{vernazza2021-large-program} shows little detail on the surface and a sort of halo around the asteroid that is probably due to the somewhat crude PSF model used in this paper. In contrast, the other two restorations (the one by \citealt{Berdeu-a-24} and ours) show details on the surface and are qualitatively quite similar.

\begin{figure}[htbp]
\centerline{\includegraphics[width=0.7\linewidth]{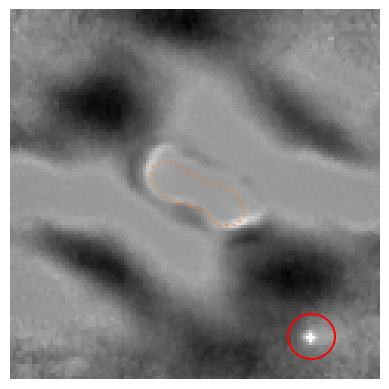}}
\caption{Filtered residual map for 216-Kleopatra. The support is shown with dotted~orange lines, and the visible moon is circled in red.}
\label{fig:kleopatra_res}
\end{figure}

Figure \ref{fig:kleopatra_res} displays the residual map for 216-Kleopatra, which corresponds to the difference between the observed image and the convolution of the estimated object with the estimated PSF. In this case, a median filter is applied to suppress hot pixels, and the result is normalized by a smoothed version of the image in order to highlight residual structures.

In Fig.~\ref{fig:kleopatra_res}, 216-Kleopatra’s moon is clearly visible (at the bottom right of the figure), suggesting that the PSF is accurately estimated. The slight over-intensity that is observed at the bottom of the asteroid may either be physical or result from asymmetry in the PSF that is not taken into account in our model.

\bigbreak
Concerning 130-Elektra, Fig~\ref{fig:elektra_deconv} shows the SPHERE/ZIMPOL image and several deconvolutions, one from \cite{vernazza2021-large-program}, one from \cite{Berdeu-a-24}, and the one using the PSF estimated with our marginal approach. Here as well, the surface shape of 130-Elektra is retrieved from the deconvolution. The estimated parameters are $r_0=18.4$ cm and $v_\phi=2.10$ rad$^2$. This corresponds to a seeing of $0.72$ at $500$\,nm and a Strehl ratio of $S=16\%$, which are consistent with the statistics. Consistently with the results on 216-Kleopatra, the deconvolution by \cite{vernazza2021-large-program} again recovers fewer surface details than either the restoration of \cite{Berdeu-a-24} or our own, whereas the latter two are qualitatively quite similar.

\begin{figure}[htbp]
\centerline{\includegraphics[width=0.7\linewidth]{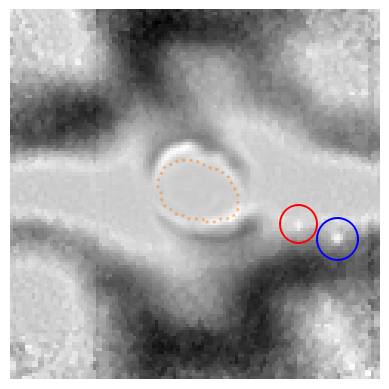}}
\caption{Filtered residual map for 130-Elektra. The support is shown with dotted orange lines, and visible moons are circled in red and blue.}
\label{fig:elektra_res}
\end{figure}

Finally, Fig.~\ref{fig:elektra_res} displays the residual map for 130-Elektra, for which the same median filter and normalization are applied to suppress hot pixels and highlight residual structures. Similarly, the deconvolution enables the detection of close, point-like objects (for instance, the moons visible on the right of Fig.~\ref{fig:elektra_res}), which attests to its overall quality.

\end{appendix}

\end{document}